\AddToHook{package/apacite/before}{\RequirePackage[final,hidelinks]{hyperref}}
\documentclass[final]{agujournal2025}
\usepackage{graphicx}
\usepackage{booktabs,tabularx,amsmath,amssymb,placeins}
\usepackage{xurl}
\providecommand{\citep}{\cite}
\providecommand{\citet}{\citeA}
\makeatletter
\def\@oddhead{\vbox to 0pt{\vss\centerline{\color{ltgray}\small \textit{A Systematic Sunward Excess of Cosmic Rays}}\vskip24pt}}
\let\@evenhead\@oddhead
\makeatother
\begin{document}
\hypersetup{pdftitle={A Systematic Sunward Excess of Cosmic Rays Hours Before ICME-Associated Disturbances Reach Earth},pdfauthor={Zongyuan Ge, Jundong Zhong, Haoyang Li, Wei Zhou, Zhao-Ming Wang},pdfkeywords={cosmic rays, interplanetary shocks, muons, space weather}}
\journalname{Journal of Geophysical Research: Space Physics}
\title{A Systematic Sunward Excess of Cosmic Rays Hours Before ICME-Associated Disturbances Reach Earth}
\authors{Zongyuan Ge\affil{1}, Jundong Zhong\affil{2,3}, Haoyang Li\affil{2},
Wei~Zhou\affil{4},~and~Zhao-Ming~Wang\affil{2}}

\begingroup
\setlength{\parskip}{0pt}
\affiliation{1}{Department of Physics, National University of Singapore,
Singapore 117551, Singapore}
\affiliation{2}{College of Physics and Optoelectronic Engineering, Ocean
University of China, Qingdao 266100, China}
\affiliation{3}{Key Laboratory of Particle Physics and Particle Irradiation (MOE),
Institute of Frontier and Interdisciplinary Science, Shandong University,
Qingdao, Shandong, 266237, China}
\affiliation{4}{School of Mathematics and Computer Science, Yunnan Minzu
University, Kunming 650504, China}
\endgroup
\correspondingauthor{Zhao-Ming Wang}{wangzhaoming@ouc.edu.cn}
\authoraddr{Zhao-Ming Wang, College of Physics and Optoelectronic Engineering,
Ocean University of China, Qingdao 266100, China. (wangzhaoming@ouc.edu.cn)}
\keypoints
{Across 140 isolated arrivals, the sunward cosmic-ray signal rises relative to transverse directions in the preceding six hours.}
{A dipole reproduces only about half of the sunward excess, suggesting a more complex cosmic-ray angular distribution.}
{In a retrospective test, adding muon data increased the number of arrivals flagged 1 to 12 hours in advance from 49 to 64 out of 111.}

\maketitle
\begin{abstract}
It remains unclear whether diverse cosmic-ray precursors share a directional pattern relative to the Sun. We analyzed Global Muon Detector Network data for 140 isolated disturbances that reached Earth during 2006--2025 and were associated with interplanetary coronal mass ejections. In the final six hours, normalized muon count-rate residuals were higher in the sunward sector and lower in the transverse sector than during quiet periods matched by universal time. The sunward excess averaged 0.084 percentage points, with a 95\% confidence interval of 0.058 to 0.111. It was positive in 102 events. This directional shift alone cannot establish whether total cosmic-ray intensity increased. The contrast distinguished prearrival from quiet periods more clearly when referenced to the Sun--Earth axis than to the local magnetic field. A fitted dipole reproduced 46\% of the mean excess in 139 events with common coverage, suggesting more complex angular structure. In a retrospective test of 111 arrivals during 2018--2025, adding muon data increased the number flagged 1 to 12 hours in advance from 49 to 64. Despite frequent false alarms, these observations could help identify approaching disturbances.

\begin{plainlanguagesummary}
A disturbance traveling from the Sun toward Earth can change the paths of cosmic rays. Because cosmic rays travel much faster than the disturbance, we may detect these changes before it arrives. When cosmic rays strike the atmosphere, they produce particles called muons. Ground-based telescopes count muons arriving from different directions. We compared two regions of the sky, one centered on the Sun and the other roughly at right angles to it. For 102 of 140 arrivals, the balance between the two signals shifted toward the Sun in the final six hours compared with quiet periods. A simple pattern with the strongest signal in one direction and the weakest in the opposite direction reproduced about half the average shift. We also tested hourly forecasts using eight years of observations. Although false alarms were frequent, adding muon data reduced the total time under alert slightly and increased the number of arrivals flagged 1 to 12 hours in advance from 49 to 64 out of 111. Tracking cosmic-ray directions from the ground could help identify solar disturbances approaching Earth.

\end{plainlanguagesummary}
\end{abstract}
\section{Introduction}\label{sec:intro}

The arrival directions of galactic cosmic rays can change hours before a solar wind disturbance reaches Earth. A fast interplanetary coronal mass ejection (ICME) can drive a shock that compresses the solar wind into a sheath \citep{kilpua2017sheaths}. When magnetic field lines connect Earth to the vicinity of the shock, cosmic rays can travel along them and reach Earth ahead of the shock \citep{ruffolo1999oblique,leerungnavarat2003losscone}. The shock itself can precede the ejecta by hours \citep{richardson2010icme,kay2026boundaries}. The subsequent evolution of the disturbance storm time ($Dst$) index depends on solar wind speed and the strength and duration of the southward interplanetary magnetic field \citep{burton1975dst,gonzalez1994storm}. We therefore align observations at the arrival of the disturbance front to avoid variable delays to storm onset and include events with little geomagnetic activity.

Both the sheath and the ejecta can temporarily reduce cosmic-ray intensity, producing a Forbush decrease (FD) \citep{cane2000fd}. An upstream observer magnetically connected to a depleted region downstream may detect a narrow deficit along the field. The width of this loss cone depends on scattering and shock geometry \citep{leerungnavarat2003losscone}. \citet{munakata2000precursors} identified precursors in 15 of 22 storms with adequate muon coverage of the sunward direction along the field, typically 6--9~hr before geomagnetic sudden commencement. On 14 December 2006, \citet{fushishita2010precursors} observed both a loss cone and a sunward excess along the field, attributing the latter to possible shock reflection and acceleration. Other events showed little dependence on pitch angle \citep{rockenbach2011}. \citet{kozai2023datamining} surveyed the frequency of different muon angular distributions around 81 interplanetary shocks.

Previous surveys have established how frequently different precursors occur, but it remains unclear whether the contrast between sunward and transverse directions increases systematically before disturbance arrival. The angle between the local field and the Sun--Earth axis varies, so a field-aligned loss cone \citep{munakata2000precursors} can lie inside or outside the sunward sector. The amplitude of equatorial anisotropy used to identify FD precursors \citep{papailiou2024criterion} does not specify the direction of enhancement, while dipole fits \citep{tortermpun2018anisotropy} retain direction but can obscure local structure. A recurring pattern relative to the Sun--Earth axis would help constrain upstream cosmic-ray transport \citep{ruffolo1999oblique,leerungnavarat2003losscone}.

We use observations from the Global Muon Detector Network to quantify the intensity contrast between sunward and transverse directions. For each of 140 isolated ICME-associated arrivals, we compare this contrast with quiet-time values at the same universal time. We find a systematic sunward excess in the final six hours. The contrast distinguishes prearrival from quiet periods more clearly when measured relative to the Sun--Earth axis than to the local magnetic field. A fitted dipole projected onto the observed sectors reproduces only part of the mean excess, suggesting a more complex angular distribution. We also examine whether the excess recurs in earlier observations and varies with shock geometry.

The emergence of the sunward excess several hours before arrival suggests that cosmic-ray observations may help identify approaching solar wind disturbances. For forecasts based on coronagraph observations of coronal mass ejections (CMEs) \citep{riley2018scoreboard}, \citet{kay2024arrival} reported mean absolute arrival time errors of 10--14~hr. Ground-based muon telescopes and neutron monitors provide complementary observations as the front approaches Earth \citep{kuwabara2006realtime,rockenbach2014network}. We test whether muon data improve hourly forecasts of disturbance arrival.

The paper is organized as follows. Section~\ref{sec:data} describes the observations and methods. Sections~\ref{sec:obs} and~\ref{sec:forecast} present the directional changes and hourly forecasts. Section~\ref{sec:discussion} discusses particle transport and warning implications. Section~\ref{sec:conclusion} summarizes the findings.

\section{Observations and Methods}\label{sec:data}

As Earth rotates, each telescope samples different directions relative to the Sun. We therefore calculated the contrast at each station before combining stations and matched each event to quiet intervals at the same universal time (UT).

\subsection{Muon observations and viewing geometry}

Coincidences between detector layers indicate the arrival directions of muons produced in atmospheric cascades. Geomagnetic deflection of the primary cosmic rays depends on their rigidity $R=pc/(|Z|e)$, where $p$ is momentum, $Ze$ is charge, and $c$ is the speed of light. For each channel we used the median rigidity and corresponding asymptotic direction outside the magnetosphere from Table~1 of \citet{okazaki2008gmdn}.

We analyzed pressure-corrected hourly rates from the Global Muon Detector Network (GMDN) for March 2006 through December 2025 \citep{gmdn2023data}. Nagoya, Hobart, Kuwait City, and S\~ao Martinho da Serra contributed 17, 13, 13, and 17 channels, respectively, with median rigidities of 55--114~GV. We excluded Kuwait data after August 2023 because the detector moved and its orientation changed. Earlier Nagoya records provided a separate test \citep{nagoyalegacy}.

\begin{figure}[htbp]
\centering
\includegraphics[width=\linewidth]{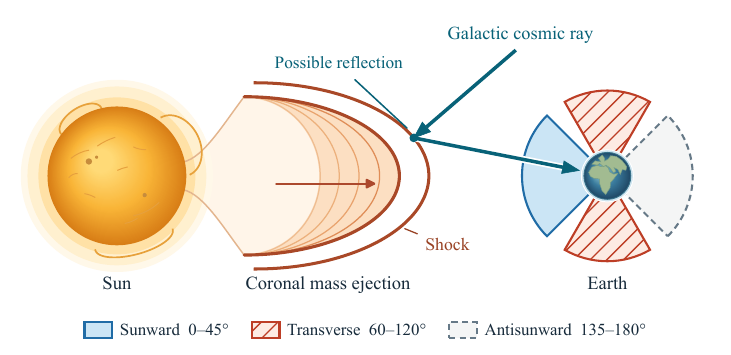}
\caption{Viewing sectors for the Global Muon Detector Network (GMDN). Solid blue shading marks the sunward cone, red hatching the transverse band, and a dashed gray outline the antisunward cone. The outer arc marks the CME-driven shock. Teal arrows illustrate a possible cosmic-ray reflection at the shock. Sizes and distances are not to scale.}
\label{fig:concept}
\end{figure}

We transformed each asymptotic viewing vector $\hat{\boldsymbol u}_c$ hourly into geocentric solar ecliptic (GSE) coordinates \citep{hapgood1992coordinates}. The vector points toward the arrival direction, opposite to the particle velocity. Its angle from the sunward axis, $\theta_c=\arccos(\hat{\boldsymbol u}_c\cdot\hat{\boldsymbol x})$, defines three fixed sectors (Figure~\ref{fig:concept}). The sunward cone spans $\theta_c\le45^\circ$, the transverse band $60^\circ\le\theta_c\le120^\circ$, and the antisunward cone $\theta_c\ge135^\circ$. Broad sectors improve simultaneous coverage at the cost of angular resolution.

\subsection{Channel normalization and directional contrast}\label{sub:contrast}

To suppress variations common to all channels at station $i$, we first normalized hourly counts $N_c$ to the preceding 27 days at the same UT. We then subtracted a scaled median across the station's channels $\mathcal C_i$ to obtain residuals $e_c$,
\begin{align}
 a_c(t)&=100\left[\ln N_c(t)-\underset{1\le k\le27}{\operatorname{med}}\ln N_c(t-24k\,\mathrm{hr})\right],\label{eq:residual}\\
 m_i(t)&=\underset{c\in\mathcal C_i}{\operatorname{med}}\,a_c(t),\qquad
 e_c(t)=a_c(t)-g_c m_i(t).\label{eq:common}
\end{align}
For small variations, $a_c$ approximates the percentage change in counts. We required positive counts, at least 14 valid baseline days, $|a_c|\le8\%$, and at least five channels for $m_i$. To estimate $g_c$, we regressed $a_c$ on $m_i$ through the origin using at least 2,000 common hours in 2006--2016. We masked a channel if at least 24 residuals were available in the preceding 48 hr and their median exceeded 0.4\% in absolute value.

For channels $\mathcal C_{iG}$ in the sunward or transverse sector ($G=S,T$), we added a floor of 0.10 in quadrature to the counting uncertainty $\sigma_c=100/\sqrt{N_c}$ to limit the weight of high-count channels. The resulting weights and sector means are
\begin{equation}
 w_c=\frac{1}{\sigma_c^2+0.10^2},\qquad
 W_{iG}=\sum_{c\in\mathcal C_{iG}}w_c,\qquad
 \bar e_{iG}=\frac{\sum_{c\in\mathcal C_{iG}}w_c e_c}{W_{iG}}.
 \label{eq:sector}
\end{equation}
We combined stations that sampled both sectors in the same hour. For the set $\mathcal I$ of such stations, the station and network contrasts are
\begin{equation}
 E_i=\bar e_{iS}-\bar e_{iT},\qquad
 q_i=\left(W_{iS}^{-1}+W_{iT}^{-1}\right)^{-1},\qquad
 E_{\rm sun}=\frac{\sum_{i\in\mathcal I}q_i E_i}{\sum_{i\in\mathcal I}q_i}.
 \label{eq:contrast}
\end{equation}
We treated hours with no qualifying station as missing. Applying the same station weights $q_i$ to both sectors gives network residuals $S$ and $T$, so $E_{\rm sun}=S-T$.

\subsection{Directional controls and dipole anisotropy}

As directional controls, we substituted the antisunward cone or aligned both sectors with the preceding three-hour mean magnetic field, requiring two valid hours. We chose the sign of the field unit vector $\hat{\boldsymbol b}$ to give a positive projection onto the nominal sunward Parker spiral direction $(1,-1,0)/\sqrt2$ in GSE. For this axis, $E_B$ denotes the cone mean minus the transverse mean and $D_B=-E_B$ measures a deficit.

To estimate the dipole contribution, we fitted a first-order anisotropy vector $\boldsymbol\xi$ with station offsets $b_i$ \citep{okazaki2008gmdn},
\begin{equation}
 e_c=b_i+\boldsymbol{\xi}\cdot\hat{\boldsymbol u}_c+\epsilon_c .
 \label{eq:vector}
\end{equation}
The fit used the weights in Equation~\ref{eq:sector} and required at least two stations with five or more channels each. We defined the signed parallel component as $\xi_\parallel=\boldsymbol\xi\cdot\hat{\boldsymbol b}$ and the perpendicular amplitude as $\xi_\perp=|\boldsymbol\xi-\xi_\parallel\hat{\boldsymbol b}|$.

\subsection{Neutron monitor observations and first-harmonic analysis}

Neutron monitors sample lower primary rigidities than muon telescopes. We used hourly pressure-corrected rates from 17 stations in the Neutron Monitor Database (NMDB) for January 2001 through August 2026 \citep{mavromichalaki2011nmdb}. We calibrated asymptotic longitudes and coupling coefficients at $Dst>-30$~nT in 2001--2016. For calibration only, we excluded three days centered on the baseline date of each ground-level enhancement in the Oulu records \citep{ouluGLE}.

At each station we measured percentage deviations from the preceding 30-day 80th percentile (minimum 240 valid hours), then subtracted the preceding 27-day mean deviation at the same UT (minimum nine days).

For UT hour $h$ and effective asymptotic longitude $\lambda_s$ in degrees east, we set $\phi_s=2\pi(h+\lambda_s/15)/24$. We fitted the corrected anomalies $a'_s$ hourly, weighting each station by the inverse of its noise variance,
\begin{align}
 a'_s &= \kappa_s A_0+c_s(A_c\cos\phi_s+A_s\sin\phi_s)+\epsilon_s,\label{eq:nm}\\
 A_1 &= (A_c^2+A_s^2)^{1/2},\qquad A_{12}=-A_c,\qquad A_{18}=-A_s.\label{eq:harmonic}
\end{align}
Here $\kappa_s$ and $c_s$ describe the responses to the common density term $A_0$ and the first harmonic, respectively. Fits required at least nine stations and a design matrix condition number $\le6$. The noon and dusk projections $A_{12}$ and $A_{18}$ preserve the sign of a directional change that the amplitude $A_1$ alone cannot resolve.

\subsection{Disturbance catalogs and near-Earth conditions}\label{sub:catalog}

The Richardson--Cane catalog assigns the arrival time $t_a$ of the leading disturbance from a sudden commencement, a spacecraft shock crossing, or an estimated onset \citep{richardson2010icme,richardson2024icmelist}. From 2010 onward we also used near-Earth shocks from NASA's Space Weather Database Of Notifications, Knowledge, Information (DONKI) \citep{ccmcDonki}. We retained the Richardson--Cane time when the nearest entries differed by at most six hours. Of 932 arrivals from January 2001 through August 2026, 498 had ICME associations, including 239 in both catalogs. The origins of the 434 DONKI-only shocks remain uncertain.

Hourly OMNI data \citep{king2005omni,papitashvili2020omni} provided near-Earth solar wind speed $V$, proton density, dynamic pressure, field magnitude $|B|$, the geocentric solar magnetospheric component $B_z$, 10.7~cm solar radio flux $F_{10.7}$, sunspot number, and the Kyoto $Dst$ index \citep{nose2015dst}. We defined storm onset as the first $Dst\le-50$~nT after 24 hr above that threshold.

\subsection{Event selection and quiet references}\label{sub:sample}

Excluding arrivals within five days after another arrival or stream interface (\ref{app:checks}) left 310 of 733 arrivals during GMDN coverage, including 148 of 331 ICME-associated arrivals. For each offset $\tau=0,3,6,12,24,48$ hr, we rounded $t_a-\tau$ down to the hour. In the 24 hr before each cutoff we required at least 12 valid hourly neutron monitor fits and 12 valid $Dst$ values. All available $Dst$ values had to exceed $-50$~nT.

For each of 297 qualifying arrivals, we randomly selected up to four same-UT quiet references within $\pm90$ days, extending to 180 then 365 days as needed. References met the same criteria at every offset. Retrospective matching also excluded references within 72~hr before an arrival or interface. The ICME subset comprised 140 arrivals and 560 references before muon coverage checks. Extending the offsets to 72, 96, 120, and 144 hr required seven days of isolation. Rematching the ICME events directly yielded 90 arrivals and 360 references.

\subsection{Statistical analysis and uncertainty}\label{sub:stats}

To trace the evolution of the signal, we aligned six-hour bins at the start of the arrival hour and required at least three valid hours per bin. We defined the sunward excess relative to the pooled quiet references as
\begin{equation}
 \Delta E_{\rm sun}=\langle E_{\rm sun}\rangle_{\rm event}
 -\langle E_{\rm sun}\rangle_{\rm ref}=\Delta S-\Delta T .
 \label{eq:decompose}
\end{equation}
Uneven viewing coverage can produce a nonzero quiet contrast. We report excesses in percentage points (pp). For equal event weighting, we subtracted each event's own reference mean.

Ranking required four valid hours per six-hour window, reducing 140 events and 549 references to 139 and 546 at $\tau=0$. For random event and pooled reference scores $X_e$ and $X_r$, the area under the receiver operating characteristic curve (ROC AUC) is
\begin{equation}
 \mathrm{AUC}=\Pr(X_e>X_r)+\tfrac12\Pr(X_e=X_r).
 \label{eq:auc}
\end{equation}
An AUC of 0.5 indicates chance ranking. Higher AUCs favor events over quiet periods. We averaged AUCs over three overlapping windows ending 0, 3, and 6 hr before arrival (near interval). For the seven-day sample we also averaged AUCs at 96, 120, and 144 hr (distant interval).

To account for clustering, we resampled occupied 27-day blocks with replacement, keeping each event with its references across cutoffs. Blocks were anchored on 1 January 2001 and extended backward for historical tests. Unless noted, brackets give pointwise 95\% confidence intervals from the 2.5th and 97.5th percentiles of 2,000 bootstrap draws. Paired analyses of the 1980--2000 records, station coverage, shocks, and dipole projections required four valid hours and used 5,000 draws.

Before examining the 2001--2005 Nagoya events, we specified a one-sided test of the sunward contrast. The fifth bootstrap percentile of the mean near AUC had to exceed 0.5.

\section{Prearrival Directional Changes and Postarrival Responses}\label{sec:obs}

\subsection{Timing and prevalence of the sunward excess}

\begin{figure}[htbp]
\centering
\includegraphics[width=.97\linewidth]{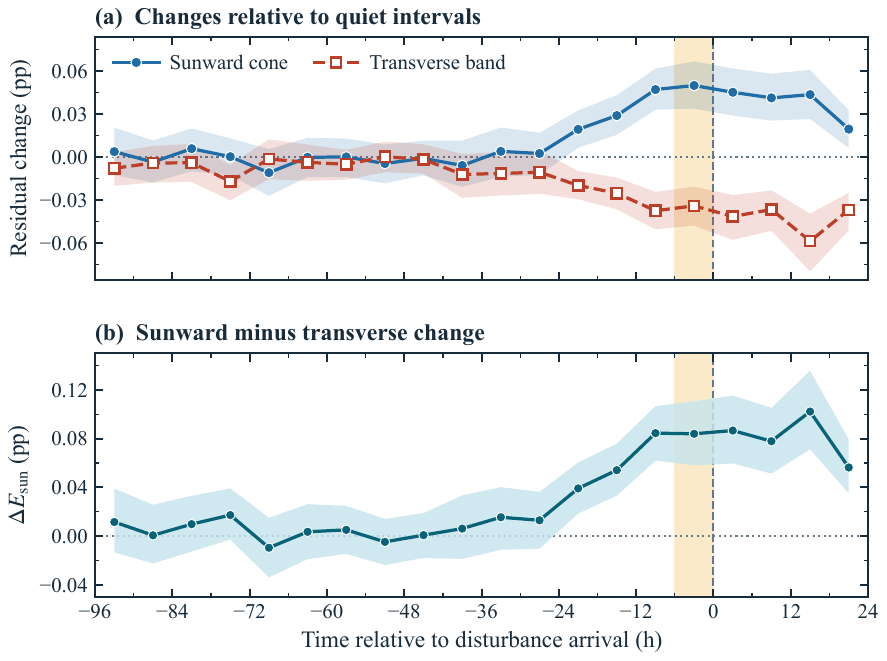}
\caption{GMDN muon count-rate residuals in six-hour bins relative to quiet intervals, in percentage points (pp). (a) Sunward cone (solid blue line, filled circles) and transverse band (dashed red line, open squares). (b) Sunward minus transverse change, $\Delta E_{\rm sun}$. Points mark bin centers and bands show pointwise 95\% confidence intervals. Gold shading marks the six hours before the arrival hour (vertical dashed line).}
\label{fig:sunward}
\end{figure}

In the final six hours, the mean sunward contrast was $+0.067$~pp for 140 isolated ICME-associated arrivals and $-0.017$~pp for 549 quiet references. The excess of $+0.084$~pp $[0.058,\,0.111]$ across 108 blocks reflected changes in both sectors (Figure~\ref{fig:sunward}a). Relative to quiet periods, the sunward residual increased by 0.050~pp $[0.034,\,0.067]$ and the transverse residual changed by $-0.034$~pp $[-0.048,\,-0.021]$.

\begin{figure}[htbp]
\centering
\includegraphics[width=\linewidth]{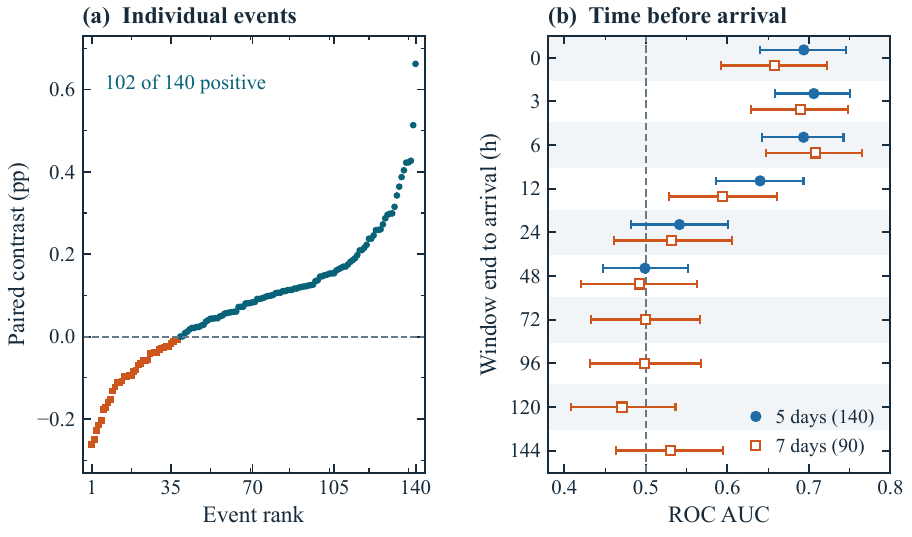}
\caption{Sunward contrast from GMDN muon observations. (a) Sorted differences between each event and its quiet references in the final six hours, in percentage points (pp). Squares and circles mark negative and positive differences. (b) ROC AUC by cutoff $\tau$ for five-day (blue circles) and seven-day (open orange squares) isolation. Counts precede coverage checks. Bars show pointwise 95\% confidence intervals. Dashed lines mark zero difference and chance ranking.}
\label{fig:timing}
\end{figure}

Successive six-hour excesses of 0.039, 0.054, 0.085, and 0.084~pp show a rise followed by a plateau over the final 12~hr (Figure~\ref{fig:sunward}b). The final paired difference was positive in 102 of 140 events, with a median of $+0.084$~pp across all 140 (Figure~\ref{fig:timing}a). The proportions were similar in 2006--2016 and 2017--2025 (67 of 92 and 35 of 48).

The mean near AUC was 0.698 $[0.655,\,0.737]$ (Figure~\ref{fig:timing}b), with 139, 137, and 136 events at $\tau=0,3,6$~hr, respectively. At the 12~hr cutoff, AUC was 0.640 $[0.587,\,0.693]$ for 135 events. At $\tau=24$ hr, the window spanned 30--24 hr before arrival and AUC fell to 0.541 $[0.482,\,0.601]$.

For 90 events with seven-day isolation, mean AUC rose from 0.500 $[0.446,\,0.553]$ four to six days before arrival to 0.685 $[0.634,\,0.734]$ near arrival. The unrounded scores gave a difference of 0.186 $[0.113,\,0.260]$. At 12 hr, AUC was 0.594 $[0.528,\,0.661]$. All intervals from 24 to 144 hr included 0.5, leaving the precise onset uncertain.

\subsection{Historical observations and independent timing checks}

Of 55 eligible ICME-associated arrivals at Nagoya in 2001--2005, 27, 34, and 36 had sufficient coverage at $\tau=0,3,6$ hr, respectively. The mean near AUC of 0.656 $[0.574,\,0.736]$ met the prespecified criterion with a one-sided lower bound of 0.586. The difference from the 48~hr AUC was less certain ($+0.083$ $[-0.074,\,0.261]$).

Of 640 geomagnetic sudden commencements in the 1980--2000 Ebro records \citep{curto2023service,curto2025series}, 377 followed five days without another commencement. We required same-UT references one to four weeks before and after each onset, free of commencements from five days before to three days after each reference. We applied no $Dst$ or neutron monitor screen.

\begin{figure}[htbp]
\centering
\includegraphics[width=\linewidth]{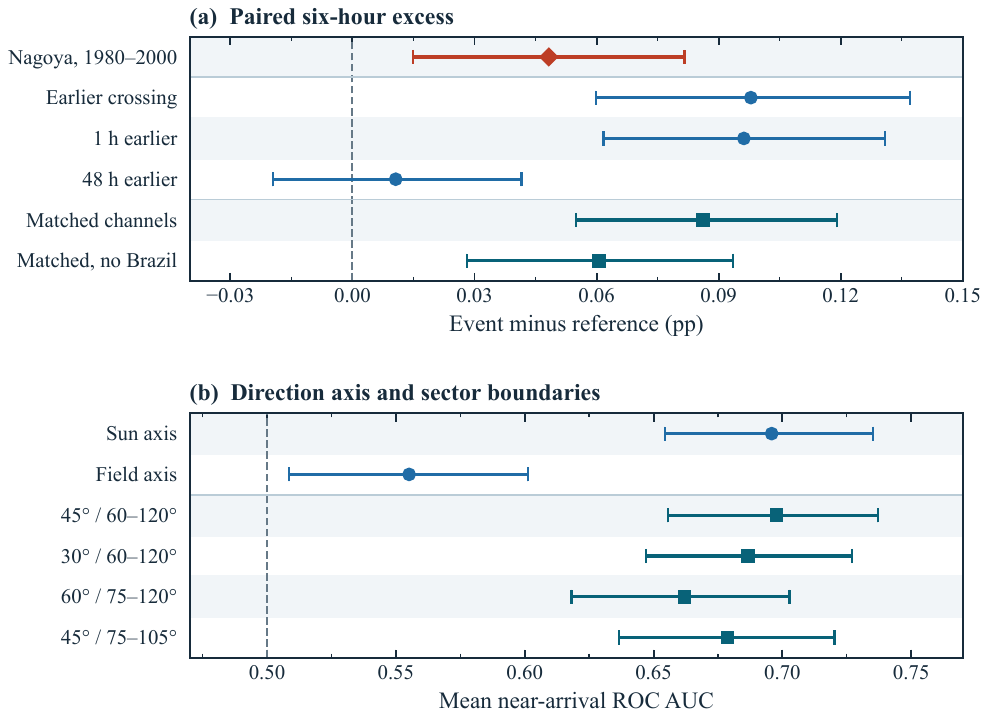}
\caption{Sensitivity of the muon-derived sunward excess. (a) Mean paired excess in percentage points (pp) for historical Nagoya muon data (diamond) and GMDN data with shifted cutoffs (circles) or matched channels (squares). Shifts are relative to the earlier of the catalog and spacecraft times. (b) Mean GMDN ROC AUC at $\tau=0,3,6$ hr. Circles compare axes on common windows. Squares compare sectors on available windows, labeled by cone half-angle / transverse range. Bars show pointwise 95\% confidence intervals. Dashed lines mark zero excess and chance ranking.}
\label{fig:controls}
\end{figure}

Of 127 usable onsets, 74 had positive differences. The mean was $+0.048$~pp $[0.015,\,0.082]$ (Figure~\ref{fig:controls}a) and remained positive using only earlier references ($+0.043$~pp $[0.007,\,0.077]$). For 122 onsets, the final excess exceeded that 48 hr earlier by 0.056~pp $[0.014,\,0.097]$. The solar origins of these disturbances remain uncertain.

A late catalog time could place postshock measurements in the final bin. Of 88 events in the seven-day sample through 2024, 37 had unique matches in both directions within three hours of a spacecraft shock crossing \citep{oliveira2023shockdb,oliveira2025shockdata}. Spacecraft detections came first in 36 cases (median lead across all matches, 44~min). Using the earlier time for each pair and shifting references by the same amount reduced the near-minus-distant AUC difference from 0.224 $[0.116,\,0.332]$ to 0.182 $[0.069,\,0.290]$.

In the five-day sample, 56 of 57 matches had usable contrasts. The excess was $+0.098$~pp $[0.060,\,0.137]$ at the earlier cutoff, $+0.096$~pp $[0.062,\,0.131]$ one hour earlier, and $+0.011$~pp $[-0.020,\,0.042]$ 48 hr earlier. The final and earliest windows differed by 0.087~pp $[0.037,\,0.137]$.

\subsection{Station coverage, viewing axis, and disturbance type}

S\~ao Martinho da Serra in Brazil contributed 39.0\% of the network weight before arrivals and 37.7\% during quiet periods. We matched channels within hourly sectors using the smaller weight for each pair. The mean excess was $+0.086$~pp $[0.055,\,0.119]$ for 139 events. Excluding Brazil left 99 events, 69 with positive differences. The mean of $+0.061$~pp $[0.028,\,0.094]$ differed by $-0.008$~pp $[-0.031,\,0.015]$ from the standard network estimate on those hours. Equal station weights and unit gains ($g_c=1$) separately gave $+0.076$ and $+0.085$~pp for 139 events.

For sectors of equal width observed over identical windows, the Sun--Earth axis gave a higher mean near AUC than the field axis (0.696 versus 0.555), a paired difference of 0.141 $[0.088,\,0.195]$ (Figure~\ref{fig:controls}b). Alternative sunward boundaries yielded 0.662--0.687 on their available windows. The antisunward contrast yielded 0.460 $[0.411,\,0.510]$. Across all 297 isolated disturbances, the deficit score $D_B$ gave 0.459 $[0.426,\,0.489]$, consistent with a net excess in the broad field-aligned cone.

For ICME-associated arrivals with seven-day isolation, the neutron monitor AUC increased from distant to near windows by 0.104 $[0.039,\,0.177]$ for the noon projection $A_{12}$ and 0.042 $[-0.028,\,0.113]$ for amplitude $A_1$. The networks differ in angular response as well as rigidity.

Changes near stream interfaces depended on the comparison interval. With five days of isolation, the difference between the mean near AUC and the 48~hr AUC was $+0.1989$ $[0.1316,\,0.2633]$ for ICME-associated arrivals and $+0.0025$ $[-0.0478,\,0.0517]$ for 223 interfaces. Over longer intervals, 163 interfaces meeting the seven-day criterion showed a near-minus-distant increase of 0.0615 $[0.0079,\,0.1142]$.

\subsection{Dependence of the sunward excess on shock properties}

\begin{figure}[htbp]
\centering
\includegraphics[width=.98\linewidth]{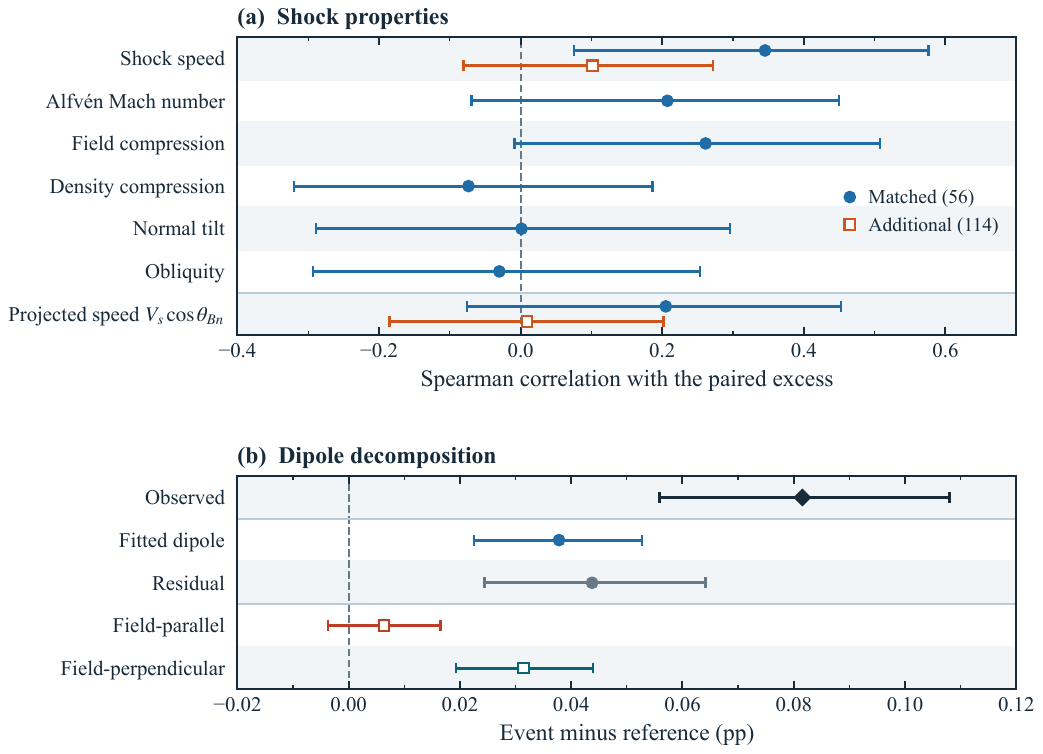}
\caption{Shock properties and dipole contributions to the sunward excess measured with GMDN muon telescopes. (a) Spearman correlations of shock properties with paired excess for matched shocks (blue circles) and additional shocks (open orange squares). The last row is exploratory. (b) Mean excess in percentage points (pp) for 139 arrivals. The observed excess (diamond) comprises the fitted dipole and residual (circles). Open squares show the field-parallel and perpendicular dipole terms. Bars show pointwise 95\% confidence intervals. Dashed lines mark zero.}
\label{fig:geometry}
\end{figure}

Shock geometry showed little association with the excess across 56 matched shocks (Figure~\ref{fig:geometry}a). Spearman correlations were $-0.030$ for obliquity $\theta_{Bn}$, the acute angle between the normal and upstream field, and 0.001 for the normal's tilt from the antisunward axis. Of six properties, including downstream-to-upstream compression ratios, shock speed $V_s$ showed the strongest correlation ($\rho=0.345$). Permuting event labels 49,999 times gave a two-sided $p=0.0095$, increasing to 0.057 after Holm correction. The projected speed $V_s\cos\theta_{Bn}$ motivated by shock reflection \citep{fushishita2010precursors} gave $\rho=0.205$ $[-0.076,\,0.453]$ in an exploratory test.

Another 114 spacecraft shocks yielded a mean excess of $+0.050$~pp $[0.022,\,0.079]$. Each lay at least five days from the original 140 arrivals and followed five shock-free days. References one to four weeks away excluded shocks, cataloged arrivals, and interfaces from five days before to three days after each reference. Correlations with speed and projected speed were 0.102 $[-0.081,\,0.272]$ and 0.009 $[-0.185,\,0.202]$. The samples share detectors and may share references.

\subsection{Dipole contributions and magnetic-field projections}

We calculated the signal each telescope would record if the angular distribution followed the fitted dipole. Replacing $e_c$ by $\hat{\boldsymbol u}_c$ in Equations~\ref{eq:sector} and~\ref{eq:contrast} gives the difference $\boldsymbol\ell$ between weighted viewing vectors. Station offsets cancel, leaving field-parallel and perpendicular contributions plus residual contrast $r$,
\begin{equation}
 E_{\rm sun}=\boldsymbol{\ell}\cdot(\xi_\parallel\hat{\boldsymbol b})
       +\boldsymbol{\ell}\cdot(\boldsymbol{\xi}-\xi_\parallel\hat{\boldsymbol b})+r .
 \label{eq:projected}
\end{equation}
We required both a dipole fit and a measured contrast when the three-hour mean field exceeded 0.5~nT in magnitude. These restrictions and event pairing slightly changed the estimate. Across 139 arrivals, the measured excess was 0.0816~pp $[0.0559,\,0.1080]$. The dipole reproduced 0.0378~pp, or 46\% of that mean, leaving 0.0438~pp $[0.0244,\,0.0642]$ in the residual (Figure~\ref{fig:geometry}b). The perpendicular and parallel contributions were 0.0315 and 0.0064~pp, respectively, a difference of 0.0251~pp $[0.0082,\,0.0421]$.

Even a radial dipole ($\xi_y=\xi_z=0$) retained 0.0202~pp perpendicular to the field. Restoring nonradial components added 0.0112~pp $[0.0030,\,0.0205]$. Swapping field axes between events and references at matched hours while holding dipoles and viewing directions fixed left 0.0256~pp, a reduction of 0.0059~pp $[-0.0019,\,0.0136]$.

\subsection{Contrasting cosmic-ray and geomagnetic responses after arrival}\label{sub:responses}

Among 139 isolated ICME-associated arrivals, the final six-hour mean of $E_{\rm sun}$ correlated weakly with minimum $Dst$ over the next 72 hr ($\rho=-0.060$ $[-0.237,\,0.132]$). We therefore compared cosmic-ray and geomagnetic responses across 931 arrivals of all types without requiring isolation. With $h$ measured from the start of the arrival hour, we defined FD depth and geomagnetic response as
\begin{equation}
 D_{\rm FD}=\underset{-24\le h<0}{\operatorname{med}} A_0(h)-\min_{0\le h<72}A_0(h),
 \qquad D_{\rm m}=-\min_{0\le h<72}Dst(h).
 \label{eq:depth}
\end{equation}
We characterized flow and field strength by peak $V|B|$ and orientation by the speed-weighted southward fraction,
\begin{equation}
 P=\max_{0\le h<24}\{V(h)|B(h)|\},\qquad
 f_s=\frac{\sum_{0\le h<72} V(h)\max[-B_z(h),0]}
           {\sum_{0\le h<72} V(h)|B(h)|}.
 \label{eq:drivers}
\end{equation}
Postarrival coverage had to reach 50\% for each response and $P$, and 80\% on common hours for $f_s$. Across 924 events, $P$ correlated with both $D_{\rm FD}$ ($\rho=0.514$) and $D_{\rm m}$ ($\rho=0.568$).

\begin{figure}[htbp]
\centering
\includegraphics[width=\linewidth]{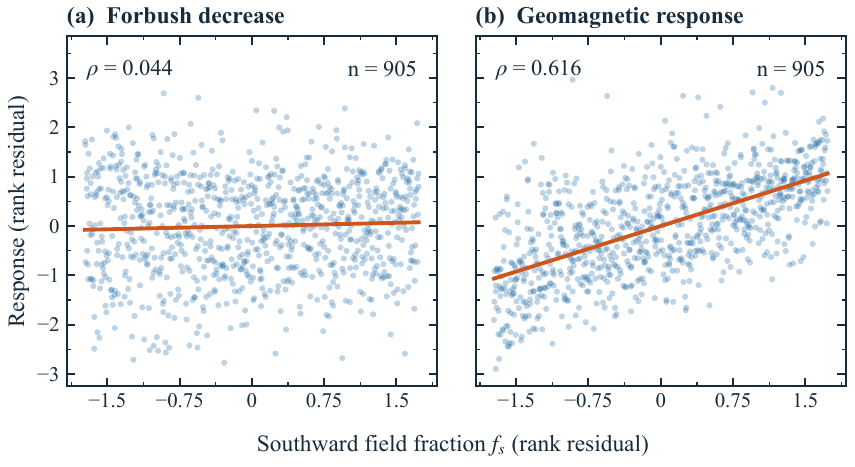}
\caption{Southward field fraction $f_s$ versus (a) Forbush decrease depth from neutron monitor data and (b) geomagnetic response $-\min Dst$. Blue points represent the same 905 arrivals. Both axes show standardized rank residuals after adjustment for peak $V|B|$. Orange lines are least squares fits and $\rho$ denotes partial rank correlation.}
\label{fig:physics}
\end{figure}

For 905 complete cases, we regressed each rank on the rank of $P$ with an intercept and correlated residuals, reranking and refitting in 2,000 paired block resamples. Partial correlations of $f_s$ with FD depth and geomagnetic response were 0.044 $[-0.034,\,0.122]$ and 0.616 $[0.566,\,0.661]$, respectively (Figure~\ref{fig:physics}). Their difference of 0.572 $[0.482,\,0.663]$ indicates a stronger association with geomagnetic activity.

\FloatBarrier
\section{Hourly Forecasts of Disturbance Arrival}\label{sec:forecast}

We evaluated hourly arrival forecasts retrospectively because both training and evaluation data informed predictor selection (\mbox{\ref{app:checks}}).

\subsection{Forecast design and evaluation}

At hour $t$, we predicted any arrival $t_{0,j}$ in a 12~hr window starting $L$ hours later, regardless of storm activity,
\begin{equation}
 y_t^{(L)}=\mathbf{1}\{\exists\,j:\ t+L\leq t_{0,j}<t+L+12\,\mathrm{hr}\}.
 \label{eq:target}
\end{equation}
Whereas $\tau$ looks back from arrival, $L$ looks forward from the decision time. Thus $L=0$ allows alerts at the start of the arrival hour. Eligible hours required a 24~hr gap since the last cataloged disturbance and complete predictors, including neutron data used only for eligibility. Training began in April 2006, with target windows ending at least 72~hr before 2017. At $L=0$, arrivals fell within 1,996 of 85,196 training windows and 1,226 of 63,713 evaluation windows in 2017--2025.

Using training means and standard deviations, we obtained standardized predictors $\boldsymbol z_t$ and fitted an $L_2$-regularized logistic model for each window (Appendix~\ref{app:forecast}),
\begin{equation}
 p_t^{(L)}=\{1+\exp[-(\beta_0+\boldsymbol{\beta}^{\mathsf T}\boldsymbol z_t)]\}^{-1}.
 \label{eq:logit}
\end{equation}
Both models used 25 baseline predictors from completed hours. One added ten muon predictors, including $D_B=-E_B$ (Table~\ref{tab:features}). Muon averages required half the hours. We carried solar wind values forward for up to three hours and capped elapsed times at 240~hr.

\begin{table}[htbp]
\centering
\caption{Hourly predictors and lookback intervals. The first five groups define the baseline and the last contains the additional muon predictors.}\label{tab:features}
\small
\setlength{\tabcolsep}{4pt}
\renewcommand{\arraystretch}{1.14}
\begin{tabularx}{\linewidth}{@{}l c >{\raggedright\arraybackslash}X@{}}
\toprule
Predictor group & Count & Measurements available at the decision hour\\
\midrule
Geomagnetic & 4 & Latest $Dst$, 24 hr minimum, 6 hr change, and time since the last storm onset.\\
Solar wind & 9 & Latest $|B|$, $B_z$, $V$, proton density, and dynamic pressure, 24 hr maxima of $|B|$ and $V$, 24 hr minimum of $B_z$, and 6 hr mean of $V\max(-B_z,0)$.\\
Season & 4 & Sine and cosine terms for annual and semiannual cycles.\\
Solar activity & 5 & Previous day's $F_{10.7}$ and sunspot number, deviations of both from their 27-day means, and deviation of $F_{10.7}$ from its 81-day mean.\\
Event history & 3 & Time since the last disturbance, arrival count and minimum $Dst$ in the corresponding window 27 days earlier.\\
\midrule
Muons & 10 & Means of $E_{\rm sun}$, $\xi_x$, $D_B$, $|\boldsymbol\xi|$, and $\xi_\perp$ over the preceding 6 and 12 hr.\\
\bottomrule
\end{tabularx}
\end{table}

We evaluated hourly ranking with AUC and average precision (AP) and probability errors with the Brier score (BS). Each model's 80th percentile over the evaluation period set its threshold $q$ for equal alert duration. For $M$ arrivals with eligible decision times $\mathcal T_j^{(L)}$, event coverage was
\begin{equation}
 H=\frac{1}{M}\sum_{j:\mathcal T_j^{(L)}\ne\varnothing}
 \mathbf 1\left\{\max_{t\in\mathcal T_j^{(L)}}p_t^{(L)}\ge q\right\}.
 \label{eq:coverage}
\end{equation}
Hourly precision measures the fraction of alert hours whose target windows contain an arrival. We assigned events to the block containing their last eligible decision, recomputed thresholds in 1,000 paired 27-day block resamples, and calculated differences before rounding.

\subsection{Forecast windows and the contribution of direction}\label{sub:ablation}

For ICME-associated arrivals within 0--12~hr, muon data improved AUC from 0.680 to 0.727 and AP from 0.0390 to 0.0484, with BS near 0.0192 for both models. In the original test across disturbance types, adding only the 3, 6, and 12~hr means of $D_B$ and the 6~hr mean of $\xi_\parallel$ changed AUC by $+0.002$ $[-0.003,\,0.007]$.

\begin{figure}[htbp]
\centering
\includegraphics[width=\linewidth]{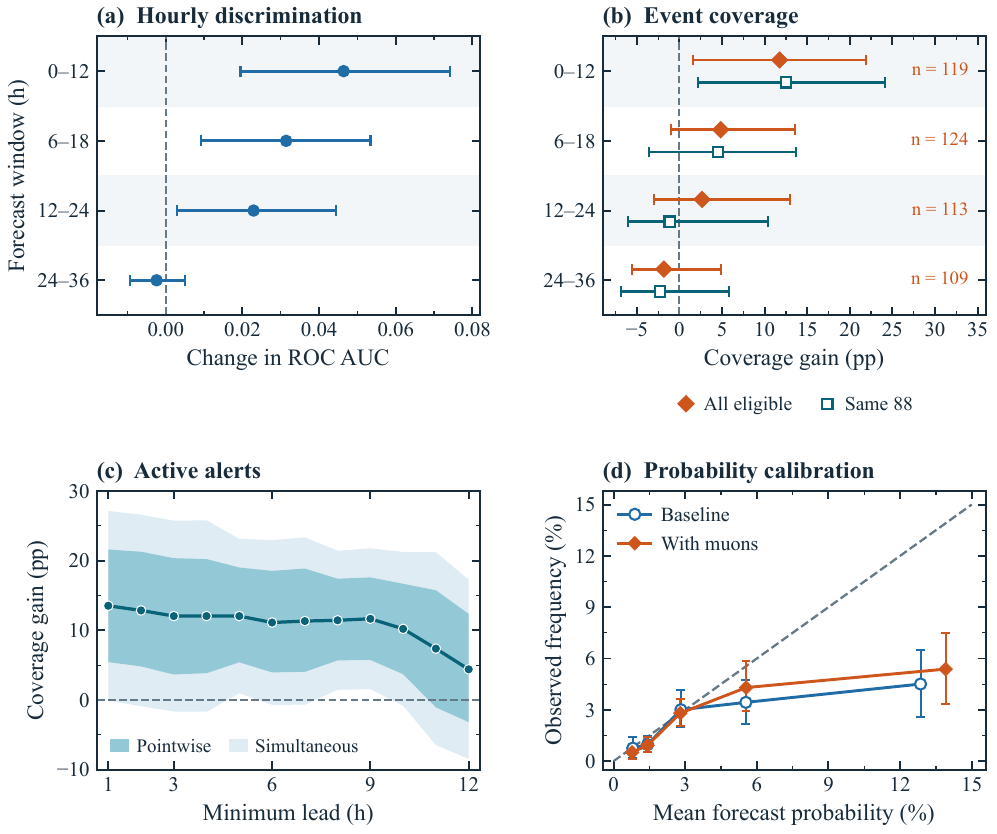}
\caption{Hourly forecasts of ICME-associated arrivals with and without GMDN muon predictors. Neutron monitor data determine eligibility only. (a, b) Changes in ROC AUC and event coverage at equal alert duration in 2017--2025. Diamonds denote all eligible arrivals ($n$) and squares the 88 common arrivals. (c, d) Forecasts 1--12~hr ahead in 2018--2025. (c) Coverage gain by minimum lead at the rolling 80th percentile, with pointwise (dark) and simultaneous (light) 95\% intervals in percentage points (pp). (d) Calibration of baseline (circles) and muon-augmented (diamonds) forecasts. The dashed line marks perfect calibration. Bars show pointwise 95\% intervals.}
\label{fig:forecast}
\end{figure}

At 12,743 alert hours per model, coverage increased from 64 to 78 of 119 arrivals ($+11.8$~pp $[1.6,\,22.0]$), or 64 to 75 excluding arrival-hour alerts. AUC gains declined with lead time (Figure~\ref{fig:forecast}a,b), from 0.046 $[0.020,\,0.074]$ at 0--12~hr to 0.031 $[0.009,\,0.053]$ at 6--18~hr, 0.023 $[0.003,\,0.044]$ at 12--24~hr, and $-0.002$ $[-0.009,\,0.005]$ at 24--36~hr. Only the first window clearly improved coverage among the 88 common arrivals (42 to 53). At 12--24~hr, coverage increased from 60 to 63 of 113 ($+2.7$~pp $[-3.0,\,13.0]$), while BS worsened by 0.0003 $[0.0001,\,0.0005]$.

The sunward contrast accounted for most of the ranking gain (Table~\ref{tab:ablation}). On identical hours, adding $E_{\rm sun}$ to the other four muon quantities increased 0--12~hr AUC by 0.018 $[0.001,\,0.035]$, whereas adding those four to $E_{\rm sun}$ changed it by $-0.003$ $[-0.011,\,0.006]$.

\begin{table}[htbp]
\centering
\caption{Hourly AUC and event coverage by muon predictor set. All models include the baseline predictors. Brackets give paired 95\% confidence intervals for AUC differences from baseline.}
\label{tab:ablation}
\small\renewcommand{\arraystretch}{1.12}
\begin{tabular*}{\linewidth}{@{\extracolsep{\fill}}lccc@{}}
\toprule
Added muon quantities & AUC & AUC change & Covered/eligible\\
\midrule
\multicolumn{4}{@{}c@{}}{0--12 hr, equal alert duration, 2017--2025}\\
None (baseline) & 0.680 & --- & 64/119\\
$E_{\rm sun}$ only & 0.730 & $+0.049$ $[0.025,\,0.074]$ & 80/119\\
Other four & 0.709 & $+0.029$ $[0.009,\,0.050]$ & 75/119\\
All five & 0.727 & $+0.046$ $[0.020,\,0.074]$ & 78/119\\
\midrule
\multicolumn{4}{@{}c@{}}{1--12 hr ahead, rolling thresholds, 2018--2025}\\
None (baseline) & 0.676 & --- & 49/111\\
$E_{\rm sun}$ only & 0.726 & $+0.050$ $[0.027,\,0.075]$ & 64/111\\
Other four & 0.705 & $+0.029$ $[0.009,\,0.050]$ & 65/111\\
All five & 0.722 & $+0.046$ $[0.020,\,0.073]$ & 64/111\\
\bottomrule
\end{tabular*}
\end{table}

\subsection{Rolling thresholds based on past scores}\label{sub:rolling}

To require advance warning, we refitted at $L=1$~hr with the same training cutoff and buffer. After accumulating scores in 2017, each model used the 80th percentile of eligible scores over the preceding 365 days, excluding the current hour. We held fitted models and thresholds fixed in 2,000 paired block resamples.

In 2018--2025, 1,140 of 56,781 hours were positive and 111 of 124 arrivals were evaluable. With muon data, 19 arrivals gained alerts and four lost them, raising coverage from 49 to 64 events (44.1\% to 57.7\%, $+13.5$~pp $[5.4,\,21.6]$). Alert time fell from 24.1\% to 23.4\% and hourly precision rose from 2.94\% to 3.62\%. Among 76 arrivals with all 12 decisions, coverage increased from 34 to 47. Removing both arrival-history predictors left an AUC gain of 0.046 $[0.017,\,0.075]$.

\subsection{Warning time, false alerts, and calibration}\label{sub:lead}

An active alert may predate the window, whereas a new alert requires an upward threshold crossing between consecutive eligible hours. We included only events for which the specified alert type and lead were observable. At 6--12~hr, active alerts covered 44 versus 56 of 108 arrivals and new alerts 14 versus 28 of 105. At exactly 12~hr, active alerts covered 28 versus 32 of 91. Simultaneous intervals across 96 comparisons (Appendix~\ref{app:forecast}) included zero even at 1--12~hr ($[-0.1,\,27.1]$~pp, Figure~\ref{fig:forecast}c).

Among 55,958 consecutive eligible hour pairs, new alerts without an arrival in the next 12~hr increased from 1,260 to 1,292 ($+0.57$ per 1,000 pairs $[-1.41,\,2.54]$). Raising the threshold to the 95th percentile reduced false alerts to 405 and 497 but left only 15 and 25 arrivals covered.

Both models overestimated the arrival frequency of 2.01\% (mean forecasts of 2.97\% and 2.99\%, Figure~\ref{fig:forecast}d). Annual recalibration reduced BS from 0.02013 to 0.01960 for the baseline and from 0.02017 to 0.01972 with muons, leaving a difference of $+0.00012$ $[-0.00009,\,0.00038]$.

\FloatBarrier
\section{Discussion}\label{sec:discussion}

A broad sunward excess can coexist with a narrow field-aligned loss cone \citep{munakata2000precursors,leerungnavarat2003losscone}. A field inclined at $45^\circ$ to the sunward direction puts the cone center on our sector boundary. Even when the axes coincide, a broader enhancement can outweigh a narrow deficit \citep{fushishita2010precursors}. With equal sector widths, the Sun--Earth axis better distinguished events from quiet periods (Figure~\ref{fig:controls}b), although our sectors cannot resolve individual loss cones. Because both sectors share a station median, their opposing shifts (Figure~\ref{fig:sunward}a) measure a relative redistribution and cannot establish a change in total intensity. For example, the sunward gradient in TeV cosmic-ray intensity observed after the 3 November 2021 shock could reflect a transient deficit near the antisunward direction \citep{cao2026transient}.

Magnetic connectivity allows fast particles to reach Earth well ahead of the front \citep{ruffolo1999oblique,leerungnavarat2003losscone}. In six hours a front moving at 500~km\,s$^{-1}$ travels 0.072 astronomical units (au). By comparison, a 60~GV particle at $90^\circ$ pitch angle in a 7~nT field has a gyroradius of about 0.19~au \citep{kozai2016}. Such particles can sample conditions beyond the local plasma, but connectivity, scattering, and front location determine when a precursor becomes visible.

Shock reflection could enhance the sunward intensity (Figure~\ref{fig:concept}). For particles returning along the field, the idealized fractional intensity gain is $2\gamma V_s\cos\theta_{Bn}/c$, where $\gamma$ is the differential spectral index \citep{fushishita2010precursors}. Neither shock sample showed the expected increase with projected speed (Figure~\ref{fig:geometry}a). However, the telescopes average over pitch angles, and the shock normal and field at reflection may differ from those at spacecraft crossing. Local measurements thus provide only an indirect test of reflection.

Density gradients near the front can also drive particle streaming through diffusion and drift \citep{cane2000fd,okazaki2008gmdn,kozai2016}. The larger field-perpendicular contribution alone provides little evidence for dominant cross-field diffusion. Even radial streaming has a component perpendicular to an oblique field, and most of the contribution persisted when we exchanged field axes between events and quiet references.

The fitted dipole reproduced 46\% of the mean excess in the observed sectors (Figure~\ref{fig:geometry}b). Finer angular structure, finite channel acceptance, and fitting errors can all contribute to the remainder. Discriminating between transport mechanisms requires folding their predicted distributions through each channel's angular and rigidity response. Particle guiding within a flux rope, proposed for June 2015 \citep{lara2026muon}, concerns a later stage of passage.

Omitting Brazil altered local-time and directional coverage and reduced the mean near AUC to 0.618 $[0.563,\,0.674]$, versus 0.678--0.693 for other single-station omissions. Muon temperature sensitivity depends on zenith angle and cutoff rigidity \citep{mendonca2019atmosphere}. Matching zenith angles yielded an AUC of 0.694 $[0.650,\,0.736]$, but rigidity responses differed and channel-specific temperature corrections were unavailable. Adjusting for $V$, its departure from the 27-day mean, $|B|$, and $F_{10.7}$ yielded 0.694 $[0.652,\,0.734]$. Reducing reference overlap gave 0.696 $[0.653,\,0.737]$. Event isolation limits extrapolation to interacting sheaths.

Whereas prearrival cosmic rays sample upstream transport, sustained southward fields favor energy transfer to the magnetosphere \citep{burton1975dst,gonzalez1994storm}. At similar peak $V|B|$, field orientation mattered more for the geomagnetic response than for FD depth (Figure~\ref{fig:physics}). FD depth also depends on particle replenishment in the sheath and ejecta \citep{cane2000fd}, while peak $V|B|$ captures neither sheath thickness nor turbulence. We used postarrival data only for interpretation.

Cosmic-ray modulation has been used to forecast ICME-driven geomagnetic storms \citep{ge2026lstm}. \citet{li2026fluctuations} found enhanced interstation fluctuations in neutron monitor counts in the days before storm sudden commencements, although these fluctuations alone did not reliably predict storms. We tested whether directional muon data improve arrival forecasts regardless of subsequent storm activity. In a separate prespecified storm-onset test, neutron predictors changed 24--48~hr AUC by $-0.010$ $[-0.026,\,0.007]$.

Distinguishing events from quiet periods 12~hr before known arrivals does not guarantee 12~hr of warning. Hourly forecasts must identify rare arrivals among all eligible hours, including those near stream interfaces. Adding the sunward contrast alone or all muon predictors flagged 64 arrivals each, with 60 in common (Table~\ref{tab:ablation}). Ranking improved, but false alerts remained frequent and probability errors changed little. The 2026 comparison used neutron monitors (Appendix~\ref{app:transfer}).

\section{Conclusions}\label{sec:conclusion}

We found a systematic sunward excess in the six hours before isolated ICME-associated arrivals. Compared with quiet periods, the sunward signal strengthened and the transverse signal weakened. The excess averaged 0.084 percentage points (95\% confidence interval 0.058--0.111), with positive values in 102 of 140 events. Excluding the Brazilian station weakened discrimination but left the mean excess positive. Earlier Nagoya observations also showed a positive mean excess before 127 geomagnetic sudden commencements of uncertain solar origin.

The Sun--Earth axis distinguished prearrival from quiet conditions more clearly than the local field axis. Across 139 events, the fitted dipole reproduced only 46\% of the mean sunward excess, leaving a statistically significant residual that may reflect finer angular structure in the cosmic-ray arrival distribution. A simple reflection model predicts a larger sunward excess at higher projected shock speeds, but neither sample showed clear evidence of this trend. Diffusion and drift driven by density gradients may also contribute.

The contrast tracked proximity to arrival more closely than subsequent storm strength. In retrospective forecasts for 2018--2025, the baseline model flagged 49 of 111 arrivals 1--12~hr ahead. Adding the sunward contrast alone or all five muon predictors raised this count to 64. The contrast accounted for most of the ranking gain. Operational use requires prospective testing with new muon data and realistic delays in catalog and OMNI updates. Despite frequent false alerts, these measurements could help prioritize periods for closer monitoring.

\FloatBarrier
\appendix
\section{Directional Screening, Observational Checks, and Forecast Methods}\label{app:checks}

\subsection{Selection of muon quantities}

After specifying $D_B$ for the deficit test, we explored eight quantities across 134 isolated disturbances in 2006--2016 and 163 in 2017--2025 (92 and 48 ICME-associated arrivals). Five met the first-period criterion of a mean near AUC at least 0.05 from 0.5 (Table~\ref{tab:screen}, $E_B=-D_B$). Both periods informed the choice of candidates and screening rules. We documented screening and historical tests locally without public preregistration.

\begin{table}[htbp]
\centering
\caption{Mean AUC for eight muon quantities under five-day isolation. Six-hour windows end 0, 3, and 6~hr before arrival. Selection uses first-period means. Brackets give second-period pointwise 95\% intervals.}\label{tab:screen}
\small
\renewcommand{\arraystretch}{1.13}
\setlength{\tabcolsep}{3pt}
\begin{tabular*}{\linewidth}{@{\extracolsep{\fill}}lccc@{}}
\toprule
Quantity & 2006--2016 & Selected & 2017--2025\\
\midrule
Sunward contrast $E_{\rm sun}$ & 0.656 & Yes & 0.602 $[0.556,\,0.644]$\\
Sunward component $\xi_x$ & 0.576 & Yes & 0.597 $[0.550,\,0.639]$\\
Field contrast $E_B$ & 0.551 & Yes & 0.533 $[0.487,\,0.580]$\\
Amplitude $|\boldsymbol\xi|$ & 0.613 & Yes & 0.521 $[0.478,\,0.564]$\\
Perpendicular amplitude $\xi_\perp$ & 0.597 & Yes & 0.501 $[0.462,\,0.541]$\\
Parallel component $\xi_\parallel$ & 0.525 & No & 0.548 $[0.503,\,0.593]$\\
Dusk component $\xi_y$ & 0.497 & No & 0.522 $[0.476,\,0.564]$\\
North component $\xi_z$ & 0.494 & No & 0.550 $[0.500,\,0.604]$\\
\bottomrule
\end{tabular*}
\end{table}

\subsection{Neutron monitor selection and checks on the Nagoya records}

We excluded the KIEL2 test series and colocated KIEL. Five stations joined the 12 core stations (Table~\ref{tab:providers}). Each addition required 75\% coverage in both 2001--2016 and January 2017--August 2026, diurnal $R^2\ge0.90$, finite density response, quiet noise $\le1\%$, and longitudes agreeing within $20^\circ$ between 2001--2008 and 2009--2016. Refitting retained all event and reference times from the original 18-station analysis.

\begin{table}[htbp]
\centering
\caption{Neutron monitor stations and data providers. Asterisks identify the five stations added to the core network.}\label{tab:providers}
\small
\setlength{\tabcolsep}{4pt}
\renewcommand{\arraystretch}{1.06}
\begin{tabularx}{\linewidth}{@{}l >{\raggedright\arraybackslash}p{0.238\linewidth} >{\raggedright\arraybackslash}X@{}}
\toprule
NMDB code & Station & Data provider\\
\midrule
\begin{minipage}[c]{.125\linewidth}\raggedright THUL\\INVK\\NEWK\\FSMT$^*$\\PWNK$^*$\\NAIN$^*$\end{minipage} & \begin{minipage}[c]{1\linewidth}\raggedright Thule\\Inuvik\\Newark/\allowbreak Swarthmore\\Fort Smith\\Peawanuck\\Nain\end{minipage} & \begin{minipage}[c]{\linewidth}\raggedright University of Delaware Department of Physics and Astronomy and Bartol Research Institute\end{minipage}\\
\midrule
SOPO & South Pole & University of Wisconsin--River Falls\\
ATHN & Athens & Physics Department, National and Kapodistrian University of Athens\\
KERG & Kerguelen & Observatoire de Paris and the French Polar Institute\\
JUNG1 & Jungfraujoch & Physikalisches Institut, University of Bern\\
MXCO$^*$ & Mexico City & Cosmic Ray Group, Geophysical Institute, National Autonomous University of Mexico\\
APTY & Apatity & Polar Geophysical Institute\\
OULU & Oulu & \href{https://cosmicrays.oulu.fi/}{Sodankyl\"a Geophysical Observatory, University of Oulu}\\
LMKS & Lomnick\'y \v{S}t\'it & Institute of Experimental Physics, Slovak Academy of Sciences\\
ROME & Rome & SVIRCO Observatory, Italian National Institute for Astrophysics and Roma Tre University\\
MOSC & Moscow & Pushkov Institute of Terrestrial Magnetism, Ionosphere and Radio Wave Propagation\\
AATB$^*$ & Almaty & Institute of Ionosphere of Kazakhstan\\
\bottomrule
\end{tabularx}
\par\smallskip
\begin{minipage}{\linewidth}\footnotesize
\textit{Note.} The International Foundation High Altitude Research Stations Jungfraujoch and Gornergrat supports JUNG1. The Slovak Research and Development Agency funded LMKS under grant \mbox{51-053805}.
\end{minipage}
\end{table}

We applied modern directions and gains $g_c$ for all 17 Nagoya channels to historical rates. Over 4,286 common hours in 2006, the two formats yielded an $E_{\rm sun}$ correlation of 0.993 and a median absolute difference of 0.00016~pp. Because the correlation fell below 0.995, we revised the criterion before historical scoring to $>0.99$ with a median absolute difference $<0.002$~pp. Correcting swapped southeast and northwest labels at $39^\circ$ zenith raised the 2001--2005 mean AUC from 0.654 to 0.656 and its one-sided lower bound from 0.584 to 0.586.

\subsection{Neutron monitor comparison in January--June 2026}\label{app:transfer}

As of 13 December 2026, public pressure-corrected GMDN records ended in 2025. We therefore tested neutron $A_{12}$ separately, adding 6 and 12~hr means (at least half the hours valid) to the baseline trained through 2016. Decisions and 1--12~hr targets fell within January--June 2026. We retained the 24~hr exclusion and rolling threshold without requiring muons. Both models flagged seven of 16 evaluable arrivals (17 total), six in common. Across 3,500 hours (184 positive, seven blocks), AUC changed from 0.571 to 0.570 ($-0.001$ $[-0.020,\,0.016]$).

Seven events had same-UT references one to four whole weeks away within this period, with no disturbances or stream interfaces from five days before to three days after each reference. Requiring four valid hours yielded a paired six-hour $A_{12}$ difference of $-0.087$~pp $[-0.198,\,0.015]$ before arrival.

\subsection{Sensitivity to solar wind convection and orbital motion}

Assuming radial flow, orbital speed $V_\oplus=30$~km\,s$^{-1}$, and $\gamma=2.7$, we divided count rates before detrending by the kinematic factor \citep{kozai2016}
\[
 1+(2+\gamma)(V u_{c,x}-V_\oplus u_{c,y})/c ,
\]
using the sunward and dusk projections of each channel's representative direction. With unchanged weights and $g_c$, the mean excess for 139 common events rose from 0.0815 to 0.0922~pp ($+0.0107$~pp $[-0.0017,\,0.0229]$).

\subsection{Identifying and timing stream interfaces}

We used a centered five-hour median of OMNI speeds (three valid hours). For each candidate, we required a rise of at least 150~km\,s$^{-1}$ from a minimum $\le450$~km\,s$^{-1}$ over $[-12,-1]$~hr to a maximum $\ge500$~km\,s$^{-1}$ over $[0,35]$~hr (at least six and 12 values, respectively). Peak density over $[-11,6]$~hr had to reach 1.5 times the median over $[-59,-12]$~hr (at least six and 24 values, respectively).

We grouped successive candidates at most 72~hr apart and retained the earliest maximum of $V(t+3)-V(t-3)$ per group. Excluding arrivals and ejecta intervals with 72~hr margins left 341 interfaces. These retrospective times mark the steepest rise, which may follow compression onset. Forecasts used no future observations.

\subsection{Forecast fitting, uncertainty, and recalibration}\label{app:forecast}

With equal hourly weights, $C=1$, and an unpenalized intercept, we minimized
\begin{equation}
 \mathcal L=-\sum_{t\in\mathcal D_{\rm train}}\left[y_t\ln p_t+(1-y_t)\ln(1-p_t)\right]
 +\frac{\|\boldsymbol\beta\|_2^2}{2C}.
 \label{eq:loss}
\end{equation}
For $N$ hours, let $P_k$ and $R_k$ denote precision and recall at successively lower thresholds, with $R_0=0$. Then
\begin{equation}
 \mathrm{AP}=\sum_k(R_k-R_{k-1})P_k,\qquad
 \mathrm{BS}=\frac{1}{N}\sum_{t=1}^{N}(p_t-y_t)^2 .
 \label{eq:scores}
\end{equation}
Simultaneous bands covered 12 minimum leads, two alert types, and rolling percentiles 80, 85, 90, and 95. For each shared bootstrap draw we standardized deviations from the original gains by their bootstrap standard deviations and recorded the largest absolute value. Multiplying its 95th percentile by each standard deviation gave the corresponding half-width.

Calibration bins had boundaries at 1, 2, 4, and 8\%, with ties assigned upward. Each January from 2018 onward, we regressed outcomes on original log odds using unpenalized logistic regression with an intercept. Training used scores since 2017 for windows ending at least 72~hr before that year. Recalibration affected only that year's probabilities. Alerts retained the original scores.

\FloatBarrier
\section*{Conflict of Interest}
The authors declare there are no conflicts of interest for this manuscript.

\acknowledgments
This work was supported by the Natural Science Foundation of Shandong Province (Grants ZR2024MA046 and ZR2026LLZ009) and the Fundamental Research Funds for the Central Universities through the Graduate Independent Research Project of Ocean University of China (Grant \mbox{3002000-842661013}).

\section*{Open Research}

\noindent\textit{Data availability.} Muon rates are available from the \citet{gmdn2023data} and the historical Nagoya archive \citep{nagoyalegacy}. We acknowledge \href{https://www.nmdb.eu/}{NMDB} \citep{nmdbRates}, established under European Union FP7 contract 213007, and the providers in Table~\ref{tab:providers} for the neutron monitor data. NASA's Space Physics Data Facility provides hourly OMNI data \citep{papitashvili2020omni}. We thank the World Data Center for Geomagnetism, Kyoto, and the Kakioka, Honolulu, San Juan, and Hermanus observatories for $Dst$ \citep{nose2015dst}.

We combined the \href{https://izw1.caltech.edu/ACE/ASC/DATA/level3/icmetable2.htm}{Richardson--Cane list} \citep{richardson2024icmelist} with DONKI shock records provided by the \citet{ccmcDonki}. We used spacecraft shock times from \citet{oliveira2025shockdata}, sudden commencements from the \citet{ebrosc}, and ground-level enhancement dates from the \citet{ouluGLE}. The matched Ebro records retain the CC BY-NC 4.0 license.

\noindent\textit{Software and derived data.} The analysis and plotting scripts, derived hourly data, event tables, station list, and checksums used in this study are publicly available on GitHub \citep{ge2026software}.\nopagebreak\newline
\mbox{\small\nolinkurl{https://github.com/HUSH-cloud/sunward-cosmic-ray-excess/releases/tag/v1.3.0}}\par
\noindent We plan to archive this revision on Zenodo before publication. The MIT license covers the code and CC BY 4.0 covers the authors' own results and figures. Source data remain subject to the providers' terms.

\end{document}